\documentclass[10pt,a4paper,twocolumn,fleqn]{article}
\usepackage[textwidth=522pt,textheight=682pt,centering,columnsep=18pt,footskip=18pt]{geometry}
\usepackage[T1]{fontenc}
\usepackage[utf8]{inputenc}
\usepackage{txfonts}

\usepackage{microtype,amsmath,amssymb,graphicx,booktabs,array,multirow}
\usepackage[numbers,sort&compress]{natbib}
\usepackage{xcolor}
\usepackage{caption}
\usepackage{courier,ragged2e,etoolbox}
\usepackage[colorlinks=true,allcolors=blue!45!black]{hyperref}
\newcommand{\RepoURL}{https://github.com/ricardofitas/DT-NVIDIA-PhysicsNeMo}
\newcommand{\Kel}{\,\mathrm{K}}
\newcommand{\degC}{\,^{\circ}\mathrm{C}}
\newcommand{\vect}[1]{\boldsymbol{#1}}
\AtBeginEnvironment{thebibliography}{\RaggedRight}

\makeatletter

\renewcommand\section{\@startsection{section}{1}{\z@}%
  {-2.5ex\@plus-1ex\@minus-.2ex}{1.3ex\@plus.2ex}{\normalfont\normalsize\bfseries}}
\renewcommand\subsection{\@startsection{subsection}{2}{\z@}%
  {-2ex\@plus-1ex\@minus-.2ex}{1ex\@plus.2ex}{\normalfont\normalsize\itshape}}
\makeatother

\hypersetup{pdftitle={Forcing Bias and Model Discrepancy in Sparse-Sensor Thermal Inference: A Transformer-Inspired Benchmark},pdfauthor={Ricardo Fitas; Sérgio Manuel Oliveira Tavares}}
\begin{document}
\twocolumn[
\begin{minipage}{\textwidth}
\centering
{\Large Forcing Bias and Model Discrepancy in Sparse-Sensor Thermal Inference: A Transformer-Inspired Benchmark\par}
\medskip
{\large Ricardo Fitas\textsuperscript{a,b}, Sérgio Manuel Oliveira Tavares\textsuperscript{a}\par}
\smallskip
{\footnotesize\itshape
\textsuperscript{a}Centre for Mechanical Technology and Automation (TEMA), Department of Mechanical Engineering, University of Aveiro, Campus Universitário de Santiago, 3810-193 Aveiro, Portugal\par
\textsuperscript{b}Cyber-Physical Simulation, Department of Mechanical Engineering, Technical University of Darmstadt, Dolivostrasse 15, 64293 Darmstadt, Germany\par}
{\footnotesize Email address: \href{mailto:rfitas99@gmail.com}{\texttt{rfitas99@gmail.com}} (Ricardo Fitas)\par}
\bigskip
\raggedright
\hrule
\medskip
\textbf{Abstract}\par
\medskip
{\raggedright\justifying
A thermal model calibrated against sparse temperature measurements can compensate for an error in ambient forcing by shifting its inferred heat-transfer coefficients. We examine when estimating an ambient offset jointly with effective conductivity and boundary heat transfer improves field reconstruction and conditional transfer, and when the offset absorbs model discrepancy. A two-dimensional equivalent-medium model inspired by a transformer is driven by historical ERA5-Land air temperatures near Aveiro, Portugal. The paired experiment comprises 2,400 finite-volume fits and 7,200 fit-by-scenario evaluations across imposed offsets, sensor layouts, noise levels, calibration periods and thermal regimes. In the nominal matched regime with nonzero offsets, pooled mean field root-mean-square error (RMSE) falls from 1.483 to 0.434 K, and the joint estimator has lower error in \(96.1\%\) of paired evaluations. With zero imposed offset, it increases mean field RMSE from 0.234 to 0.455 K. At low noise in the nominal nonzero-offset cases, mean joint-estimator field RMSE is 0.179 K with two separated sensors and 0.395 K with two clustered sensors. A \(15\%\) increase in the reference winding source yields an apparent 3.976 K offset in the zero-offset, four-sensor, low-noise case. The weather input is historical reanalysis, and the thermal observations and ambient offsets are synthetic. A separate data-access audit documents how public grid and environmental records could support future field validation with authorised temperature measurements.\par}
\medskip
{\footnotesize\textbf{Keywords:} inverse heat transfer, transformer thermal modelling, ambient-temperature bias, sparse sensors, ERA5-Land, parameter identifiability\par}
\medskip
\hrule
\end{minipage}
\vspace{1.1em}
]
\section{Introduction}
Transformer thermal models relate loading to insulation temperature and inform asset management. A model should reproduce observed temperatures and respond credibly to changes in load, ambient temperature and cooling. Established equivalent-circuit models represent this response with a small number of thermal parameters \citep{swift2001theory,swift2001application}. Dynamic formulations and hot-spot approximations differ in their data requirements and thermal detail \citep{susa2005power,susa2009simple,aslam2021}. Djamali and Tenbohlen~\citep{djamali2017} review the assumptions of these models and their use in monitoring. Loading guides establish the operational context \citep{iec2018,ieee2026loading}. The temperature and ageing calculations specified in those guides lie outside the scope of this study.

Spatial models can resolve temperature gradients that lumped models omit. Transformer winding studies show that winding geometry, oil-flow distribution and conjugate heat transfer affect the predicted temperature field \citep{torriano2010,torriano2012,zhang2018}. Resolving those processes requires detailed information on the asset and cooling system. An effective diffusion model provides a tractable benchmark for testing calibration methods under controlled conditions. Its coefficients describe an equivalent medium, and its maximum is a grid-scale temperature. Both quantities would require an asset-specific interpretation in a digital twin, together with parameter updating and uncertainty quantification \citep{rasheed2020,wagg2020,kapteyn2021}.

External conditions add uncertainty to transformer thermal models. Some formulations account for wind and solar irradiance \citep{environment2024}. Field-data studies report that parameters fitted to an IEC top-oil model can vary with ambient temperature \citep{souza2026ambient}. Such variation may reflect physical dependence, errors in another input or omitted heat sources. Reanalysis provides temporally consistent meteorological histories over large areas \citep{hersbach2020,munoz2021}. Grid-cell air temperature can differ from conditions at a transformer enclosure. Using a historical reanalysis series therefore raises a calibration question: how much of the inferred response reflects heat transport, and how much compensates for error in the ambient input?

Inverse heat-conduction methods can estimate thermal properties and boundary quantities jointly. Shang et al.~\citep{shang2025joint} estimate conductivity and boundary heat flux from sparse temperatures and examine the effects of sensor placement and noise. Bidou et al.~\citep{bidou2026inverse} study transient two-dimensional inverse problems with fixed and moving heat sources. Temperature-sensor bias has also been investigated as a separate experimental correction \citep{woodbury2025bias}. Here the offset enters the ambient boundary input, while the internal observations carry random noise. Inverse-problem and calibration theory explain how model discrepancy complicates the interpretation of fitted parameters \citep{kaipio2005,kennedy2001}. Work on state-dependent constitutive relations also shows how the governing equation and observation operator jointly constrain what can be recovered \citep{ju2026identifiability}. Those results concern unknown functions and leave uniqueness for the three constant parameters considered here unresolved.

Physics-informed neural networks (PINNs) incorporate governing equations into parameter estimation \citep{raissi2019,karniadakis2021,cai2021heat}. They have been applied to transformer thermal behaviour \citep{bragone2022}, including a study of sensor placement \citep{li2026sensors}. Differences in residual-gradient scale and training dynamics can yield a small composite loss alongside substantial solution error \citep{wang2021gradient,wang2022ntk,krishnapriyan2021}. Training strategies \citep{wang2023guide}, inverse-problem error analysis \citep{mishra2022inverse} and Bayesian formulations \citep{yang2021bpinns} address complementary aspects of this difficulty. A conservative finite-volume solver is a practical comparator when the forward model is inexpensive and only a few constant parameters are unknown.

We ask under which conditions estimating a constant ambient offset improves calibration with sparse observations and subsequent transfer to different weather and loading, and under which conditions the offset compensates for model discrepancy. The paired design varies sensor count, placement, imposed offset, observation noise and source specification. Both estimators use the same observations, historical forcing and prescribed load within each comparison. We evaluate parameter recovery, reconstruction at unobserved locations and performance during withheld and independent periods. Historical weather provides the forcing, and the controlled numerical model provides the thermal observations. The study examines the design of the calibration problem for this benchmark.

\section{Thermal model and environmental forcing}
\label{sec:model}
\begin{figure*}[t]
\centering
\includegraphics[page=1,width=\textwidth]{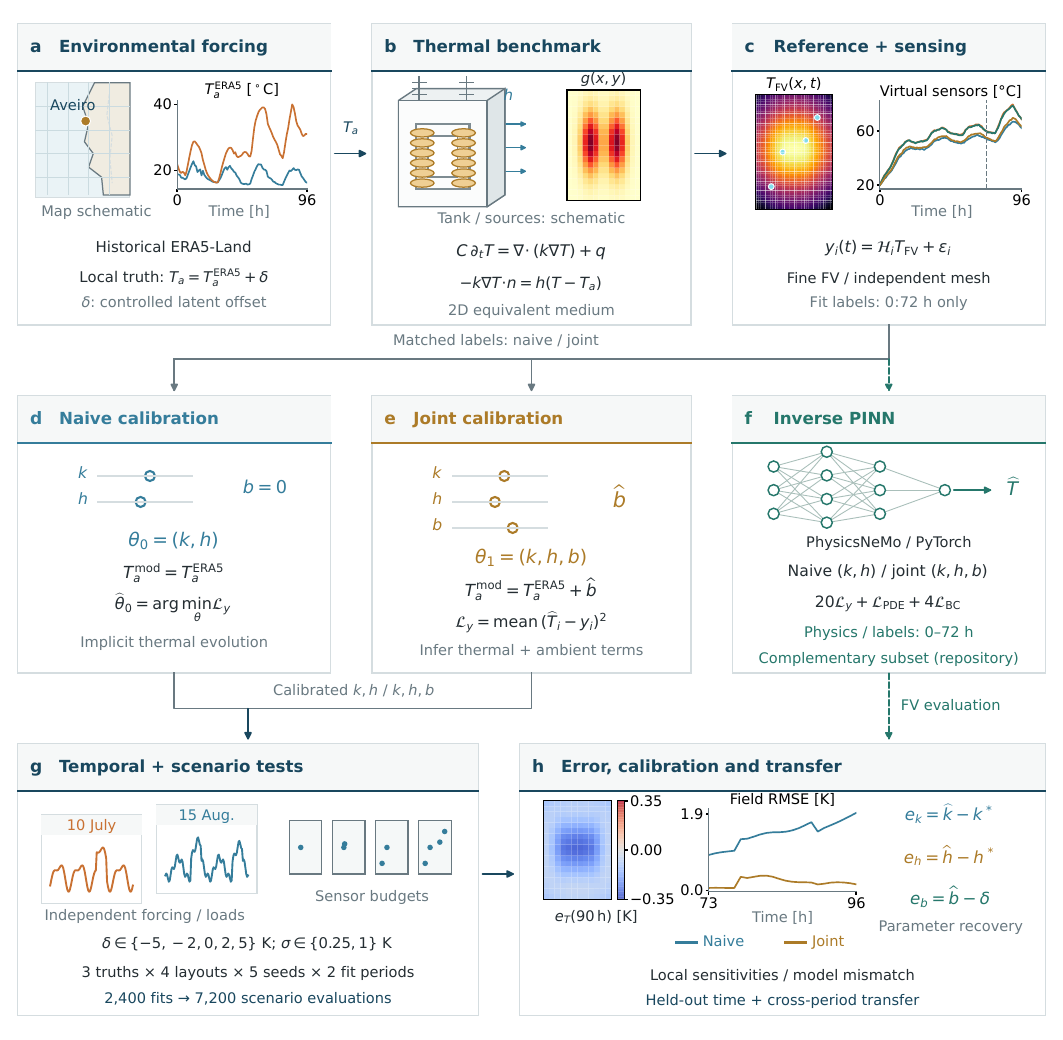}
\caption{Scientific workflow for thermal inference with uncertain local ambient temperature. Historical ERA5-Land forcing and a controlled offset drive the equivalent thermal domain. A finer finite-volume reference generates virtual sensor labels. The baseline and joint inverse estimators use matched labels; the latter additionally estimates an ambient correction. A complementary inverse-PINN subset is documented separately in the repository and is excluded from the primary comparison. The tank, map, network, and parameter controls are schematic. Ambient traces are retrieved ERA5-Land series, and the source and load icons follow the prescribed model. The thermal, sensor, and error miniatures show the prespecified nominal June case with $\delta=+5\Kel$, $0.25\Kel$ noise, four spread sensors, and seed 11. Panel c shows the reference field at hour 90; panel h shows the joint-minus-reference field at that hour and the paired field RMSE over hours $73$--$96$. The curves are not confidence intervals.}
\label{fig:workflow}
\end{figure*}

Figure~\ref{fig:workflow} summarises the workflow. Historical reanalysis supplies the ambient forcing. A numerical reference solution supplies the temperature fields and synthetic sensor observations.

\subsection{Equivalent-medium heat balance}
The model represents a homogeneous equivalent medium per unit axial depth on the rectangular cross-section \(\Omega=[0,0.8]\times[0,1.2]\,\mathrm{m}^2\). The temperature satisfies
\begin{equation}
 C\,\partial_t T = k\nabla^2T+q_c+q_wg(x,y)L(t)^2,
 \label{eq:heat}
\end{equation}
with a uniform initial temperature \(T(x,y,0)=20\degC\) and a Robin boundary condition,
\begin{equation}
 -k\nabla T\cdot\vect n=h[T-T_a(t)].
 \label{eq:robin}
\end{equation}
The volumetric heat capacity is $C=1.8\times10^6\,\mathrm{J\,m^{-3}K^{-1}}$. The uniform source term and the winding-source amplitude are $q_c=250\,\mathrm{W\,m^{-3}}$ and $q_w=950\,\mathrm{W\,m^{-3}}$, respectively. The nominal effective conductivity is $k=12\,\mathrm{W\,m^{-1}K^{-1}}$, and the nominal boundary heat-transfer coefficient is $h=8\,\mathrm{W\,m^{-2}K^{-1}}$. They govern spatial heat redistribution and boundary heat exchange, respectively. The equivalent-medium formulation omits oil circulation, individual winding conductors, insulation, tank fins, detailed loss distributions and three-dimensional heat paths.

The unnormalised winding-source profile is the sum of two Gaussian lobes,
\begin{equation}
 \widetilde g(x,y)=\sum_{x_j\in\{0.26,0.54\}}
 \exp\left[-\frac{(x-x_j)^2}{2(0.075)^2}
           -\frac{(y-0.63)^2}{2(0.24)^2}\right],
\end{equation}
which we normalise to obtain \(g\) with a unit spatial mean on each finite-volume mesh. This preserves the integrated source at a given load across meshes. The dimensionless calibration load, with \(t_h\) in hours, is
\begin{align}
 L_c(t_h)={}&0.85+0.18\sin[2\pi(t_h-6)/24]\nonumber\\
           &+0.08\sin(2\pi t_h/8)
             +0.30\,\mathbb I_{[78,90)}(t_h).
 \label{eq:load}
\end{align}
The load and heat sources are prescribed synthetically. Solutions of Eqs.~\eqref{eq:heat}--\eqref{eq:robin} provide numerical reference temperatures.

\subsection{Historical ambient-temperature input}
Hourly ERA5-Land two-metre air temperatures \citep{munoz2021,cds2019era5land} were retrieved through the Open-Meteo Historical Weather API with the ERA5-Land product explicitly selected \citep{OpenMeteoHistorical}. The requested coordinates near Aveiro were $40.641^{\circ}$N, $8.653^{\circ}$W. The returned grid-cell centre was $40.6^{\circ}$N, $8.7^{\circ}$W, with a reported elevation of $26\,\mathrm{m}$. Elevation adjustment was disabled. The June--August 2022 record contains all 2,208 hourly values in UTC. Copernicus provides the underlying reanalysis product, and Open-Meteo redistributes it.

The two calibration windows begin on 1 June and 1 July 2022. The independent transfer windows begin on 10 July and 15 August 2022. Each simulation spans hours 0 through 96, including the initial state. The July transfer window overlaps a hot episode documented for Portugal by IPMA \citep{IPMA2022July}. We describe it as a hot-weather case because the formal heatwave criterion was not checked for the selected coastal grid cell. Air temperature is the only meteorological forcing used.

\begin{figure*}[t]
\centering
\includegraphics[page=2,width=0.88\textwidth]{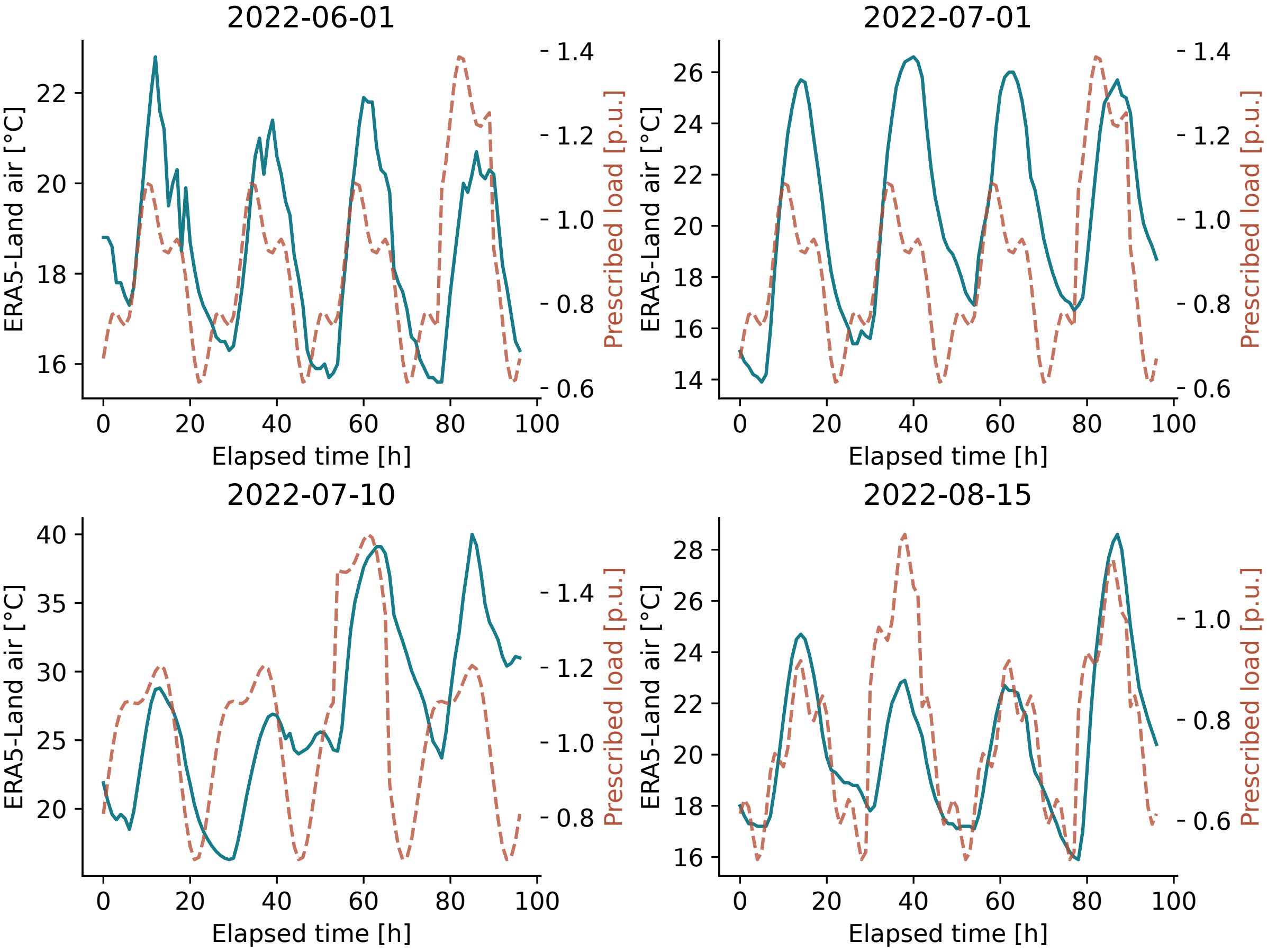}
\caption{Historical ERA5-Land air temperatures and prescribed synthetic loads in the two calibration and two independent transfer windows. The plotted ambient series is shown before the controlled local offset is added. Each scenario begins from the same stipulated uniform initial temperature; both weather and loading change during transfer.}
\label{fig:inputs}
\end{figure*}
Figure~\ref{fig:inputs} presents the four environmental and load histories.

A prescribed constant offset \(\delta\) is added to the historical series to define the ambient input used by the reference model:
\begin{equation}
 T_a^{\mathrm{true}}(t)=T_a^{\mathrm{ERA5}}(t)+\delta.
 \label{eq:ambient_truth}
\end{equation}
The same offset is retained in transfer. This assumption isolates the response of the calibration to a known input error. The experiment provides no estimate of the difference between ERA5-Land and an on-site thermometer.

\subsection{Conservative discretisation}
We discretise the energy balance using cell-centred finite volumes \citep{patankar1980} and advance the solution with backward Euler. Interior-face conductances use the effective conductivity \(k\). At an exterior face, the half-cell conduction resistance and Robin resistance act in series:
\begin{equation}
 G_b=\left(\frac{\Delta n}{2k}+\frac1h\right)^{-1}.
 \label{eq:conductance}
\end{equation}
Here \(\Delta n\) is the cell width normal to the boundary. Multiplying \(G_b\) by the face length gives the conductance per unit axial depth. The series resistance accounts for conduction between the cell centre and boundary face before exchange with the ambient air.

The reference calculations use $32\times48$ cells and a $150\,\mathrm{s}$ time step. The inverse calculations use $12\times18$ cells and a $900\,\mathrm{s}$ time step. For evaluation, we interpolate the reference solution to the coarse cell centres and compare point values. The distinct meshes introduce a discretisation difference while retaining the same model structure. A finer reference calculation with $48\times72$ cells and a $75\,\mathrm{s}$ step, together with discrete energy-balance checks, assesses implementation and discretisation effects \citep{celik2008}.

\section{Sparse-sensor calibration and identifiability}
\label{sec:calibration}
For positive elapsed times, hourly synthetic observations at each selected sensor position \(\vect x_s\) are generated by adding Gaussian noise to the reference temperatures:
\begin{equation}
 y_{s,n}=T^{\mathrm{ref}}(\vect x_s,t_n)+\epsilon_{s,n},
 \qquad \epsilon_{s,n}\sim\mathcal N(0,\sigma^2).
 \label{eq:observations}
\end{equation}
The initial temperature field is prescribed exactly and the initial observation is unperturbed. Subsequent sensor noise is independent of the imposed ambient offset in Eq.~\eqref{eq:ambient_truth}. Both estimators minimise the same sum of squared sensor residuals over hours 0--72, including the initial sample, with ambient input
\begin{equation}
 T_a^{\mathrm{model}}(t)=T_a^{\mathrm{ERA5}}(t)+b.
 \label{eq:ambient_estimator}
\end{equation}
The baseline estimator fits \((\log k,\log h)\) with \(b\) fixed at zero. The joint estimator also fits \(b\), expressed in kelvins and scaled by \(1\Kel\) in the optimisation coordinates. The target of \(b\) in a matched model is the imposed offset \(\delta\). The objective is
\begin{equation}
 \mathcal J(\vect\theta)=\frac12
 \sum_{s,n\in\mathcal D_c}
 \left[T_{\vect\theta}(\vect x_s,t_n)-y_{s,n}\right]^2.
 \label{eq:objective}
\end{equation}
For the noisy observations, the independent Gaussian error model with constant variance makes the unweighted least-squares objective proportional to the negative log-likelihood up to an additive constant. No spatial or temporal error correlation is estimated.

We impose closed bounds of $3\le k\le30\,\mathrm{W\,m^{-1}K^{-1}}$, $3\le h\le20\,\mathrm{W\,m^{-2}K^{-1}}$ and $-10\le b\le10\Kel$. The bounds are specified before fitting. We use trust-region reflective nonlinear least squares with exact forward sensitivities of the discrete model and a common starting point \((k,h,b)=(10,10,0)\). The solver allows up to 100 objective evaluations, with function and step tolerances of \(10^{-9}\) and a gradient tolerance of \(10^{-8}\). Solver failures and bound hits are recorded.

Linearising the Robin heat flux \(q_b=h(T-T_a)\) gives
\begin{equation}
 \mathrm d q_b=(T-T_a)\,\mathrm dh
              +h(\mathrm dT-\mathrm db),
 \label{eq:confounding}
\end{equation}
where the historical component of the ambient input is held fixed. Changes in \(h\) and \(b\) can partly compensate for one another through the boundary heat flux, while \(k\) influences spatial redistribution. Equation~\eqref{eq:confounding} motivates the use of spatially separated sensors and provides a local argument for possible parameter coupling. Multiplying \(C\), \(k\), \(h\) and both source amplitudes by a common positive factor leaves the temperature problem invariant. Prescribing \(C\) and the source amplitudes in the inverse model removes this scaling ambiguity.

We compute the residual Jacobian \(J_{ij}=\partial r_i/\partial\theta_j\) in coordinates \((\log k,\log h,b/1\Kel)\). Its singular values and condition number characterise local sensitivity under this scaling. A small singular value indicates a parameter direction that weakly changes the sensor temperatures. For a prespecified subset, we compare three starting points and evaluate the objective over a grid of fixed offsets from \(-10\) to \(10\Kel\), refitting the thermal coefficients at each offset. These diagnostics assess local conditioning and initialisation sensitivity for the selected cases.

\section{Numerical experiment}
\label{sec:protocol}
\subsection{Paired design and transfer conditions}
Table~\ref{tab:design} defines 1,200 observation configurations with two fits per configuration. For each combination of calibration period, thermal regime, offset, noise level and seed, we generate a master noise array. Each layout uses the entries for its selected sensors, so layouts share the perturbations at common locations. The two estimators fit identical observations for each configuration.

\begin{table*}[t]
\centering\small
\caption{Prespecified factorial design. All thermal observations are synthetic. Each of 2,400 fits is evaluated in three scenarios, giving 7,200 scenario evaluations.}
\label{tab:design}
\begin{tabular}{p{0.22\textwidth}p{0.71\textwidth}}
\toprule
Factor & Levels or definition\\
\midrule
Calibration start & 1 June and 1 July 2022, UTC; labels at hours $0$--$72$\\
Truth regime & Nominal $(k,h)=(12,8)$; alternate $(8,12)$; nominal coefficients with true winding heat source multiplied by $1.15$\\
Imposed ambient offset & $\delta\in\{-5,-2,0,2,5\}\Kel$\\
Observation noise & Independent Gaussian noise, $\sigma=0.25$ or $1.0\Kel$\\
Sensor layout & One near-source sensor; two clustered sensors; two spread sensors; four spread sensors\\
Noise realisation & Five seeds: 11, 23, 37, 51 and 71\\
Estimator & Baseline $(k,h)$ with $b=0$; joint $(k,h,b)$\\
Evaluation scenarios & Calibration-window hours $73$--$96$; independent 10 July and 15 August windows, hours $1$--$96$\\
\bottomrule
\end{tabular}
\end{table*}

The five candidate sensor positions, in metres from the lower-left corner, are \(S_1=(0.16,0.24)\), \(S_2=(0.28,0.60)\), \(S_3=(0.52,0.72)\), \(S_4=(0.64,0.96)\) and \(S_5=(0.30,0.68)\). The four layouts are \(\{S_2\}\), \(\{S_2,S_5\}\), \(\{S_1,S_2\}\) and \(\{S_1,S_2,S_3,S_4\}\), respectively. The two layouts with two sensors isolate the effect of placement at fixed sensor count within this prescribed design.

We estimate parameters using only the calibration observations at hours 0--72 and reserve the remaining 24 hourly samples for evaluation. The independent transfer windows use different historical weather and prescribed synthetic loads,
\begin{align}
 L_J(t_h)={}&1.00+0.22\sin[2\pi(t_h-4)/24]\nonumber\\
 &+0.10\sin(2\pi t_h/12)+0.35\mathbb I_{[54,66)}(t_h),\\
 L_A(t_h)={}&0.72+0.15\sin[2\pi(t_h-9)/24]\nonumber\\
 &+0.06\sin(2\pi t_h/6)+0.25\mathbb I_{[30,42)}(t_h)\nonumber\\
 &+0.20\mathbb I_{[78,90)}(t_h).
\end{align}
Each transfer calculation begins from the prescribed uniform field at \(20\degC\) and uses the historical reanalysis series and prescribed load over that window. Transfer temperatures are excluded from fitting. The evaluation therefore measures conditional temperature prediction given these inputs and initial conditions.

The nominal and alternate matched regimes use the same governing equations and source amplitudes in the reference and inverse models. In the source-mismatch regime, the reference winding-source amplitude is 1.15 times the amplitude used by both estimators. This controlled discrepancy tests whether the ambient correction absorbs the omitted winding heat and whether the resulting fit transfers to different loads. Parameters fitted in the mismatch regime are effective values for the misspecified model.

\subsection{Evaluation and numerical checks}
The primary field metric is root-mean-square error over all evaluation times and cell centres:
\begin{equation}
 E_T=\left[\frac{1}{N_tN_x}\sum_{n,j}
 (T^{\mathrm{model}}_{j,n}-T^{\mathrm{ref}}_{j,n})^2\right]^{1/2},
\end{equation}
Both estimators use the same evaluation coordinates and times. The peak metric first takes the spatial maximum of each field at each time, then computes the RMSE of those maxima over time. The peak refers to the maximum on the evaluation grid. The paired difference \(\Delta E_T=E_T^{\mathrm{joint}}-E_T^{\mathrm{baseline}}\) is negative when the joint estimator reduces field RMSE. We also examine \(b-\delta\), relative coefficient errors in the matched regimes, sensor residuals, solver termination, bound hits and local sensitivity.

The pilot uses nominal coefficients, four spread sensors, a noise standard deviation of \(0.25\Kel\), one seed and imposed offsets of \(0\) and \(+5\Kel\). We compare analytic and central-difference Jacobians, check discrete energy balance independently and test spatial and temporal refinement. The respective acceptance thresholds are a relative Jacobian discrepancy below \(10^{-4}\), an absolute energy-balance residual below \(10^{-7}\,\mathrm{W\,m^{-1}}\) and a refinement field RMSE below \(0.1\Kel\). The thresholds assess numerical implementation and discretisation. All main-campaign fits are retained independently of the pilot outcome.

\subsection{Computational implementation}
The paired comparison uses the conservative finite-volume estimator described above. In a separate exploratory exercise, six inverse-PINN runs used PyTorch~\citep{paszke2019} and NVIDIA PhysicsNeMo~\citep{physicsnemo2026} on a CPU. The implementation can also select a GPU. The exploratory results are retained in the project archive and excluded from the paired comparison.

\section{Results}
\label{sec:results}
\subsection{Numerical verification and campaign completeness}
Across six checks at two coefficient settings, the maximum relative discrepancy between analytic and central-difference sensitivities was \(4.55\times10^{-9}\). An independent calculation of the face fluxes gave a signed discrete energy-balance residual of \(-2.27\times10^{-12}\,\mathrm{W\,m^{-1}}\). Refining the nominal pilot calculation from \(32\times48\) cells at \(150\,\mathrm{s}\) to \(48\times72\) cells at \(75\,\mathrm{s}\) changed the field by \(0.0123\Kel\) RMSE on the common evaluation grid. Spatial and time-step refinement alone yielded \(0.00226\Kel\) and \(0.0117\Kel\) RMSE, respectively. The pilot passed all three numerical thresholds.
The refinement results quantify sensitivity to the tested resolutions. Uncertainty due to the equivalent-medium assumptions remains outside this check. The campaign completed all 2,400 fits and 7,200 fit-by-scenario evaluations without solver failures. One joint fit reached the lower offset bound, returning \(b=-10\Kel\) in the nominal June case with one sensor, \(\delta=-5\Kel\), \(\sigma=1\Kel\) and seed 23. All fits, including this bound hit, are included in the reported metrics.

\subsection{Ambient-offset correction under matched equations}
Table~\ref{tab:pooled} separates the zero-offset controls from the nonzero-offset cases. In the nominal matched regime with nonzero offsets, the mean field RMSE falls from \(1.483\) to \(0.434\Kel\), and the joint estimator has lower error in \(96.1\%\) of the 960 paired evaluations. In the alternate matched regime it falls from \(1.629\) to \(0.525\Kel\), with lower error in \(93.6\%\) of the pairs. These pooled results describe the specified calibration periods, noise levels, sensor layouts, offsets and evaluation scenarios. The fraction of improved pairs is a descriptive result for this design.

\begin{table*}[t]
\centering\small
\caption{Field RMSE pooled descriptively across the prespecified numerical configurations and three evaluation scenarios. Each row combines both calibration periods, both noise levels, four layouts and five seeds; rows for nonzero offsets also combine four imposed offsets. Each pair comprises the two estimators evaluated on the same scenario. The complete per-fit comparisons are retained in the repository.}
\label{tab:pooled}
\begin{tabular}{llrrrrr}
\toprule
Regime & Offset & Pairs & Baseline [K] & Joint [K] & Difference [K] & Joint lower\\
\midrule
Nominal & Zero & 240 & 0.234 & 0.455 & +0.221 & 31.3\%\\
Nominal & Nonzero & 960 & 1.483 & 0.434 & $-1.049$ & 96.1\%\\
Alternate & Zero & 240 & 0.279 & 0.502 & +0.223 & 35.8\%\\
Alternate & Nonzero & 960 & 1.629 & 0.525 & $-1.104$ & 93.6\%\\
Source mismatch & Zero & 240 & 2.191 & 1.934 & $-0.257$ & 60.4\%\\
Source mismatch & Nonzero & 960 & 2.672 & 2.023 & $-0.649$ & 58.8\%\\
\bottomrule
\end{tabular}
\end{table*}

With zero imposed offset, mean field RMSE increases from \(0.234\) to \(0.455\Kel\) in the nominal regime and from \(0.279\) to \(0.502\Kel\) in the alternate regime. The joint estimator has lower field RMSE in \(31.3\%\) and \(35.8\%\) of paired evaluations, respectively. Even with matched governing equations and sources, observation noise and discretisation differences can shift the fitted correction away from zero.

The prespecified June case with four spread sensors, \(\delta=+5\Kel\) and \(\sigma=0.25\Kel\) illustrates parameter compensation. Across five noise seeds, the baseline estimates are \(k=10.870\pm0.068\,\mathrm{W\,m^{-1}K^{-1}}\) and \(h=6.648\pm0.012\,\mathrm{W\,m^{-2}K^{-1}}\), compared with the stipulated values of 12 and 8 in the same units. Joint fitting gives \(k=11.906\pm0.083\) and \(h=8.043\pm0.028\) in those units, with \(b=5.165\pm0.054\Kel\). Values after \(\pm\) are sample standard deviations across repeats. The fitted mean offset remains slightly above the imposed value, consistent with a reference--inverse discretisation difference.

\subsection{Sensor geometry and local parameter information}
\begin{figure*}[t]
\centering
\includegraphics[page=3,width=0.88\textwidth]{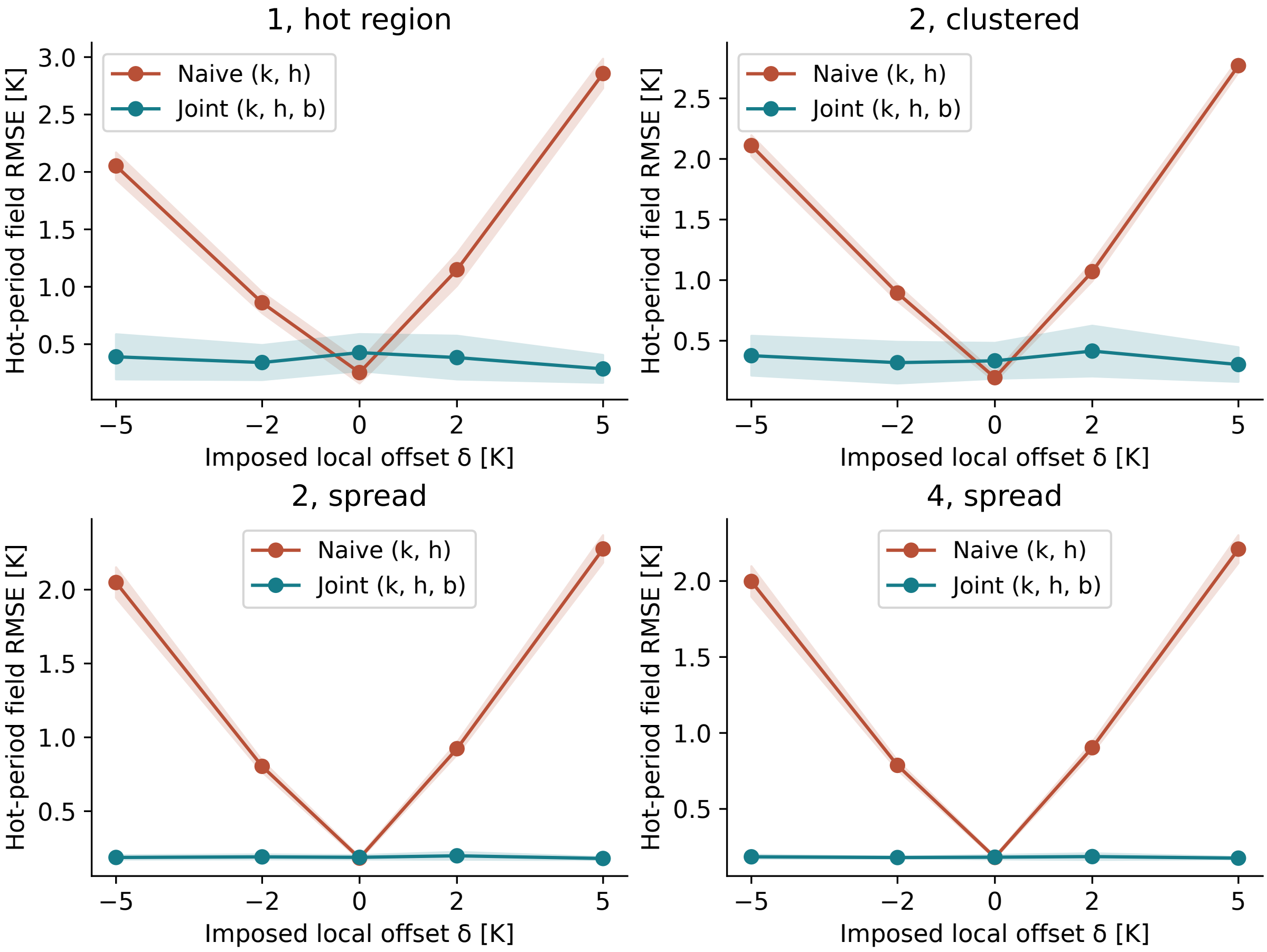}
\caption{July transfer field RMSE versus imposed offset for the nominal regime and $\sigma=0.25\Kel$, shown separately by sensor layout. Curves average both calibration periods and five seeds; bands indicate their sample standard deviation. Both estimators are given the historical July ambient input and prescribed July load. The bands describe spread across these cases and are not confidence intervals.}
\label{fig:layouts}
\end{figure*}

Figure~\ref{fig:layouts} shows July transfer field RMSE for nominal coefficients at the lower noise level. Across the nonzero-offset cases, pooling both calibration periods and all three evaluation scenarios gives mean joint-estimator field RMSEs of \(0.377\Kel\) for one sensor, \(0.395\Kel\) for two clustered sensors, \(0.179\Kel\) for two spread sensors and \(0.174\Kel\) for four spread sensors. Each average includes 120 evaluations. At fixed sensor count, the separated pair performs better than the clustered pair for the layouts tested.

In the prespecified June case with \(\delta=+5\Kel\), \(\sigma=0.25\Kel\) and seed 11, the joint residual Jacobian condition numbers are 294.0, 285.7, 85.7 and 87.8 for the one-sensor, two-clustered, two-spread and four-spread layouts, respectively. The corresponding smallest singular values in the specified parameter coordinates are 0.549, 0.792, 2.530 and 3.515. The one-sensor Jacobian is locally full rank in this case, with substantially weaker conditioning than the spread layouts.

\begin{figure*}[t]
\centering
\includegraphics[page=4,width=0.88\textwidth]{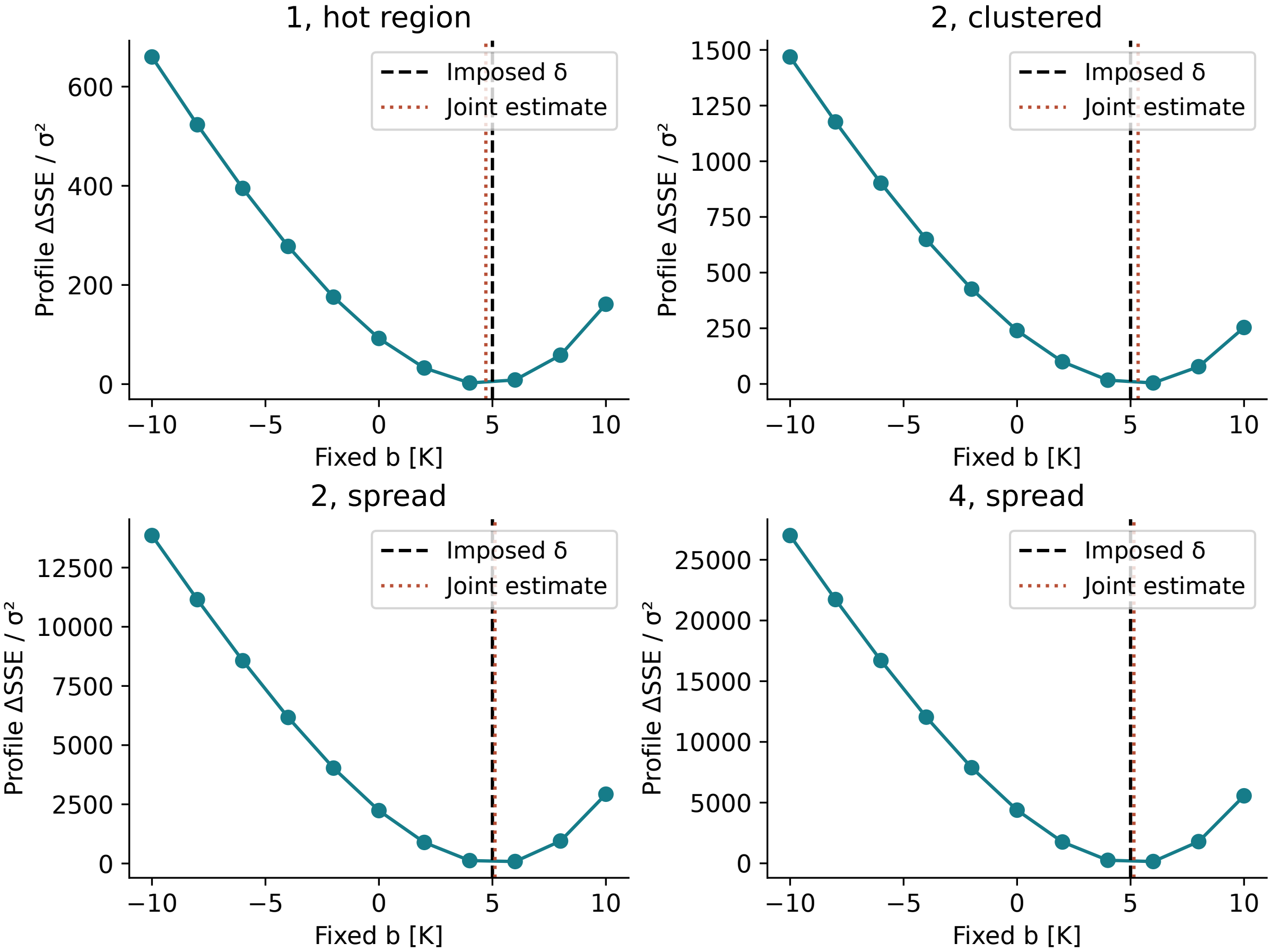}
\caption{Profile objectives for the prespecified nominal June case with $\delta=+5\Kel$, $\sigma=0.25\Kel$, and seed 11. At each fixed offset, $k$ and $h$ are refitted. The plotted increase in the sum of squared residuals is relative to the free joint fit and divided by $\sigma^2$. Each panel uses its own vertical scale. These profiles diagnose sensitivity; no posterior or confidence interval is inferred.}
\label{fig:profiles}
\end{figure*}

The profile objectives in Fig.~\ref{fig:profiles} indicate greater sensitivity to the offset in the spread layouts. Within each layout, all three starting points converge to effectively the same joint estimate. Across starts, the fitted offset varies by less than \(4.6\times10^{-7}\Kel\), and the largest coefficient difference is below \(5.8\times10^{-7}\) in the corresponding units. This agreement is specific to the tested subset. The diagnostics do not establish uniqueness across the design.

\subsection{Independent-window transfer and source mismatch}
\begin{figure*}[t]
\centering
\includegraphics[page=5,width=0.80\textwidth]{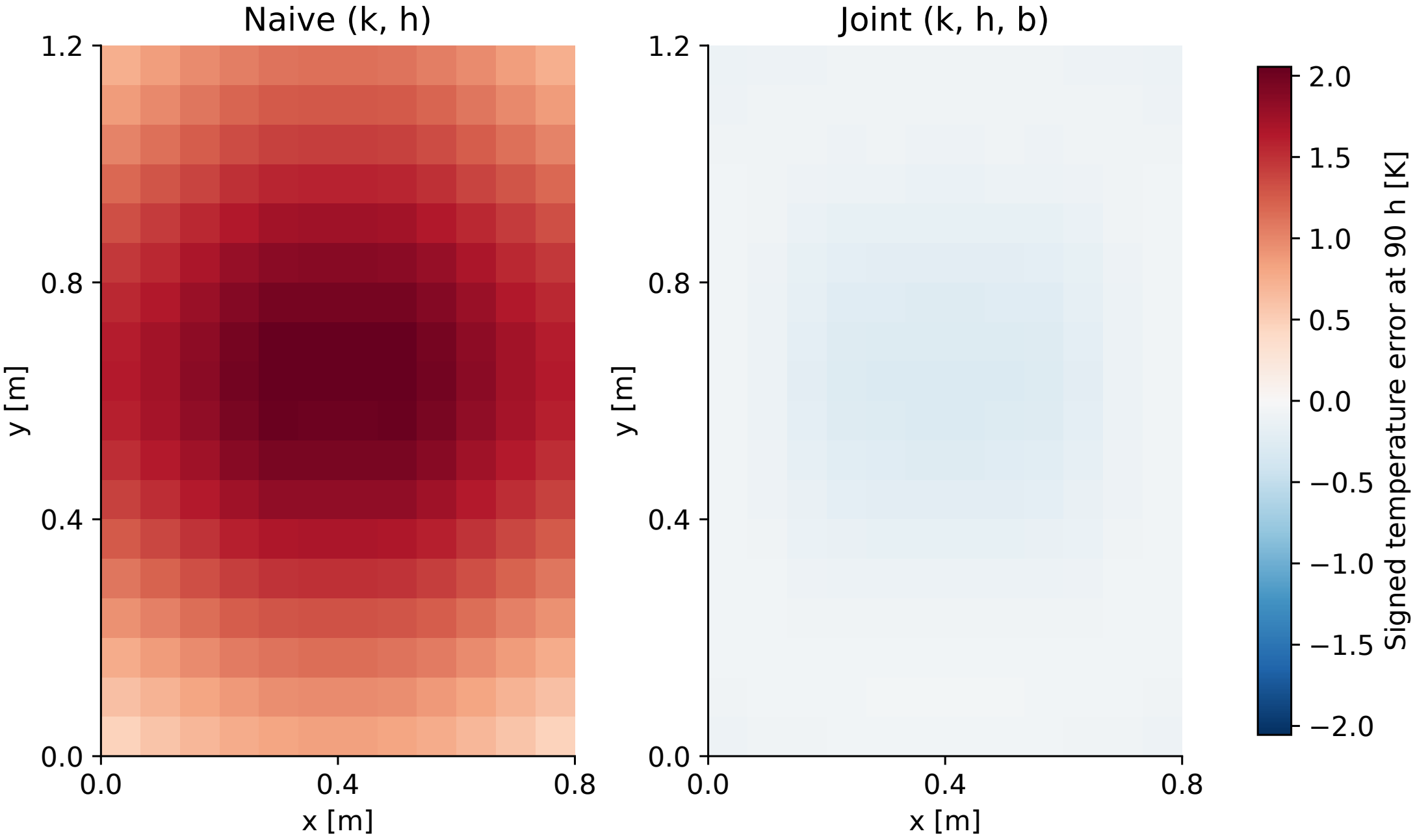}
\caption{Signed temperature errors at hour 90 for the prespecified nominal June case, $\delta=+5\Kel$, $\sigma=0.25\Kel$, four spread sensors, and seed 11. Both panels use the same symmetric colour scale and common evaluation grid. This is a numerical field comparison, not an observed transformer temperature map.}
\label{fig:fields}
\end{figure*}

Averaged over five seeds in the prespecified case, joint fitting reduces error in all three evaluated scenarios (Table~\ref{tab:transfer}). July field RMSE falls from \(2.126\pm0.023\) to \(0.178\pm0.008\Kel\), and August field RMSE from \(1.214\pm0.008\) to \(0.119\pm0.003\Kel\). The transfer runs use the fitted parameters without updating them against transfer temperatures. Figure~\ref{fig:fields} shows the smaller spatial error for seed 11 at hour 90 of the calibration window, within the withheld interval. Table~\ref{tab:pooled} gives the corresponding aggregate comparisons across the wider design.

\begin{table*}[t]
\centering\small
\caption{Conditional integration for the prespecified nominal June case with $\delta=+5\Kel$, four spread sensors, and $\sigma=0.25\Kel$. Values are the mean $\pm$ sample standard deviation over five paired seeds. Peak denotes the maximum on the common evaluation grid.}
\label{tab:transfer}
\begin{tabular}{llccc}
\toprule
Metric & Estimator & Withheld hours $73$--$96$ & July transfer & August transfer\\
\midrule
Field RMSE [K] & Baseline & $1.438\pm0.027$ & $2.126\pm0.023$ & $1.214\pm0.008$\\
 & Joint & $0.223\pm0.012$ & $0.178\pm0.008$ & $0.119\pm0.003$\\
Peak RMSE [K] & Baseline & $2.105\pm0.037$ & $2.632\pm0.031$ & $0.981\pm0.009$\\
 & Joint & $0.293\pm0.024$ & $0.228\pm0.020$ & $0.153\pm0.013$\\
\bottomrule
\end{tabular}
\end{table*}

\begin{figure*}[t]
\centering
\includegraphics[page=6,width=0.83\textwidth]{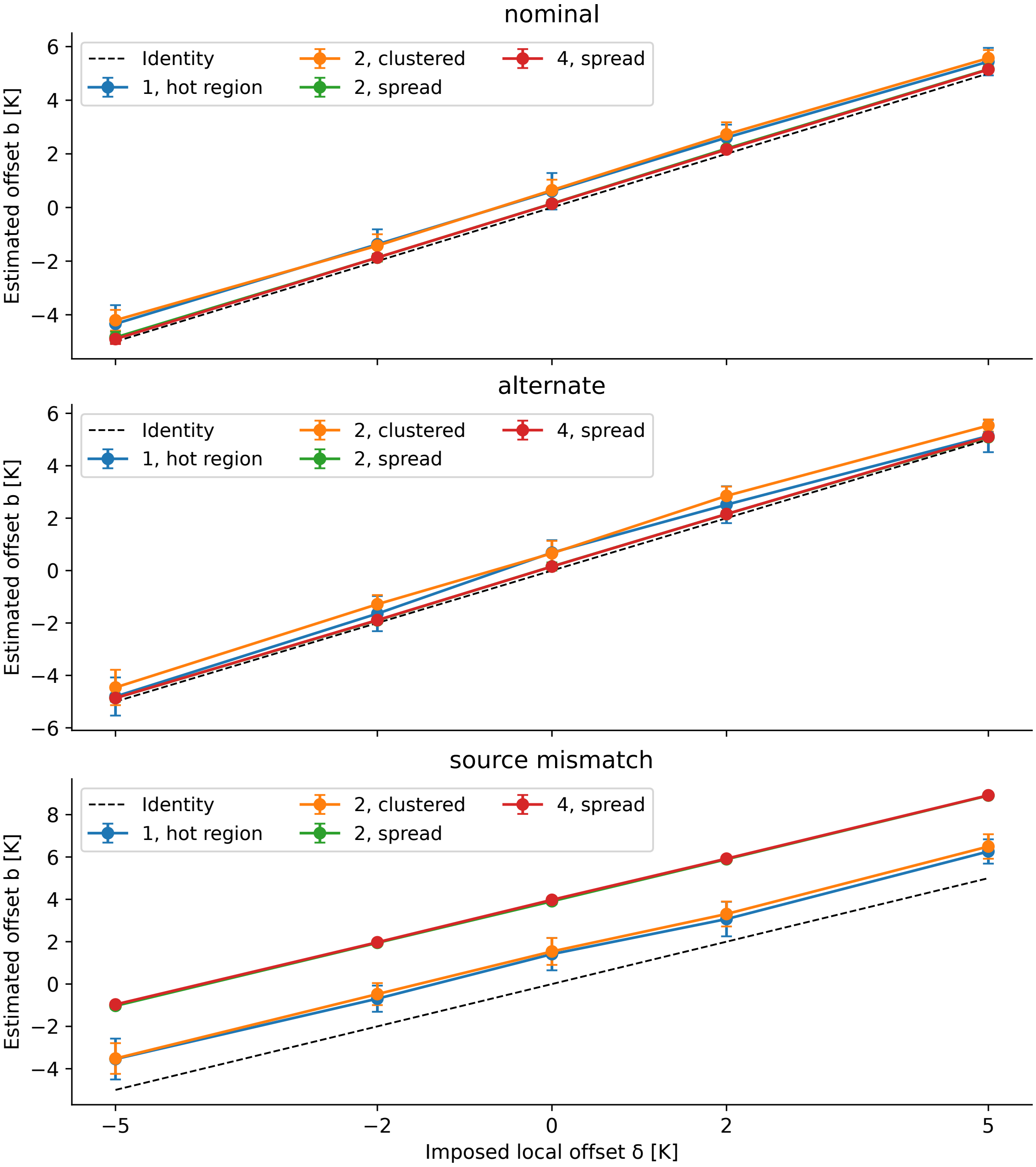}
\caption{Estimated offsets versus imposed offsets in the two matched regimes and the source-amplitude-mismatch regime, at $\sigma=0.25\Kel$. Each marker represents the average across two calibration periods and five seeds; error bars show their sample standard deviation. The dashed identity line indicates correct recovery of the imposed offset. Its displacement in the bottom panel reveals compensation for unmodelled winding heat, rather than error in measured ERA5-Land data.}
\label{fig:confounding}
\end{figure*}

When the reference winding-source amplitude is \(15\%\) higher than assumed, a lower field RMSE can coexist with a biased offset estimate. At zero imposed offset, with four spread sensors and \(\sigma=0.25\Kel\), the joint fit estimates \(b=3.976\pm0.077\Kel\) across the two calibration periods and five seeds per period. The estimated conductivity and boundary heat-transfer coefficient are \(k=10.240\pm0.049\,\mathrm{W\,m^{-1}K^{-1}}\) and \(h=8.298\pm0.027\,\mathrm{W\,m^{-2}K^{-1}}\). The positive offset compensates for missing winding heat. Figure~\ref{fig:confounding} shows the departures from the identity line across offsets and layouts.

For nonzero offsets in the mismatch regime, joint estimation lowers field RMSE in \(58.8\%\) of paired evaluations and reduces the pooled mean from \(2.672\) to \(2.023\Kel\). The benefit depends on the numerical configuration and the adequacy of the heat-source model. The repository retains the per-fit results for all cases.

\section{Grid--environment integration and a field-validation route}
\label{sec:integration}
\subsection{Public grid records and environmental covariates}
An asset-level extension could combine E-REDES grid records with meteorological covariates. Infrastructure inventories help locate assets, and energy or loading records describe electrical excitation at their published scale. Each record should retain its source, units, reporting interval and geographical coverage. Inferring current or thermal losses for an individual transformer also requires asset-specific information, including rating, power factor, network allocation and the load-to-loss relationship. The integration therefore distinguishes recorded energy from derived loading proxies.

\begin{figure*}[t]
\centering
\includegraphics[page=7,width=0.94\textwidth]{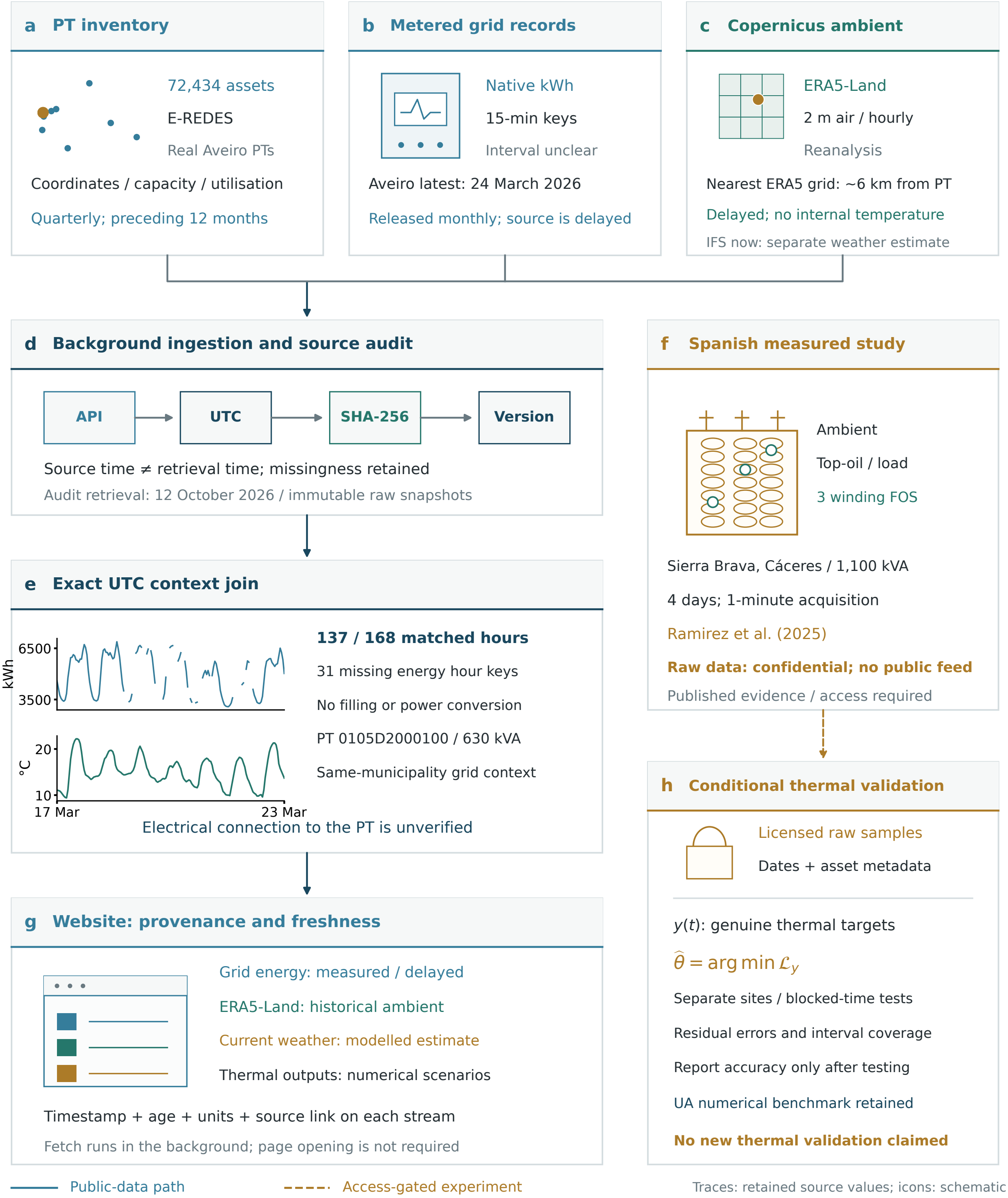}
\caption{Audited public-data integration and access-gated thermal validation. E-REDES inventory and native substation energy values are paired with hourly ERA5-Land 2 m air temperature as contextual data; electrical connectivity between the selected distribution post and substation remains unverified. Traces show retained 17--23 March 2026 UTC source values and missing energy keys, with 137 of 168 hourly keys matched. The Spanish field case provides published experimental evidence, but its raw measurements are confidential. Calibration and claims about accuracy or interval coverage require authorised thermal targets, dates and asset metadata. Icons are schematic; the map shows ten published Aveiro inventory positions. The existing synthetic campaign remains separate.}
\label{fig:data-integration}
\end{figure*}

Copernicus ERA5 and ERA5-Land provide reproducible meteorological histories \citep{hersbach2020,munoz2021,cds2019era5land}. A geolocated asset record can be associated with a documented grid cell. Records available only for an administrative area require a regional association with explicit spatial uncertainty. Figure~\ref{fig:data-integration} shows how these distinctions carry through to calibration, evaluation and display.

\subsection{Executed data-access and alignment audit}
We retrieved the grid and environmental records on 12 October 2026 \citep{eredes2026pt,eredes2026energy,eredes2026network}. The selected distribution post, \texttt{0105D2000100}, has a published rating of 630 kVA and a maximum-utilisation band of 20--39\% over the preceding twelve months. The inventory is updated quarterly. An energy series is available for the separate Aveiro HV/MV substation \texttt{0105S5001500}. Its electrical connection to the selected distribution post remains unverified, so the series provides context for Aveiro at the published substation scale. The weather request used the distribution-post coordinates and returned a grid cell about 6.0 km from that location.

For 17--23 March 2026 UTC, the energy API returned 566 records for 672 nominal quarter-hour slots. The modal interval was 15 min, although the dataset description specifies hourly observations. ERA5-Land provided all 168 hourly air-temperature values. An exact UTC timestamp join at the hour matched 137 of 168 possible pairs (81.5\%). The raw archive retains off-hour records. The join used no interpolation, gap filling or energy aggregation. Because the meter-interval convention remains unverified, energy was retained in kWh. The audit assesses availability, gaps and temporal alignment.

Preliminary ERA5-Land reanalysis is typically available after about five days \citep{ecmwf_era5_land_documentation}. The energy dataset is published monthly, and the latest Aveiro record returned in the audit was dated 24 March 2026. We retain separate source-processing and retrieval timestamps and record the CC BY 4.0 attribution listed in the public metadata. These fields document the age and cadence of the historical records.

\subsection{Spanish measurement evidence and access conditions}
Ramirez et al.~\citep{Ramirez2025RBA} evaluate a transformer at the Sierra Brava floating photovoltaic installation in Cáceres, Spain, using ambient temperature, top-oil temperature, load and three fibre-optic winding temperature channels. Their sensor configuration provides a precedent for experimental evaluation. The authors state that the underlying data are confidential. A direct comparison using those records would require authorised access and verification of the asset, measurement dates and sensor definitions.

A field comparison would need to match the asset, time interval and predicted quantity to the sensor records. An asset model and observation operator must map the thermal state to each top-oil or winding measurement, and the equipment metadata must support a load-to-loss relationship. To test sensitivity to ambient forcing, the same asset model and load history could be evaluated using local ambient measurements, reanalysis temperatures and a simple baseline such as a constant ambient input.

\subsection{Forecast verification, confidence and update semantics}
A field study should use distinct contiguous periods for fitting, calibrating predictive uncertainty and testing, with a range of loads and weather regimes. All methods should use the same information available at each forecast origin, including only forecasts already issued. Later reanalysis can support retrospective analysis. Evaluation should report RMSE, MAE, errors during high-temperature periods, and prediction-interval coverage and width by forecast horizon and operating regime.

A prospective data pipeline would quality-check incoming observations and publish timestamped snapshots. The display should include the measurement interval, source update time, retrieval time, reporting cadence, spatial coverage, completeness and source link. Model updates would require eligible new temperature observations. In their absence, refreshed grid and environmental records can update model inputs or scenarios, while the accuracy and calibration of temperature predictions remain unevaluated.

\section{Discussion}
\label{sec:discussion}
\subsection{What an ambient correction can and cannot identify}
The matched-regime results show that an ambient correction can substantially improve reconstruction when a nonzero offset is present, while the zero-offset controls quantify the cost of fitting an unnecessary parameter. Under source mismatch, improved fit and accurate offset recovery can diverge. The value of the extra parameter therefore depends on how well the observations separate its effect from noise and model discrepancy.
The physical interpretation of \(b\) depends on the model class. With matched equations, known sources and a constant imposed offset, \(b\) has a defined target. With missing heat input, uncertain boundary transfer or an incorrect initial field, the fitted value can absorb other errors. This interpretation is consistent with the calibration-discrepancy problem \citep{kennedy2001} and is relevant when fitted thermal coefficients appear to depend on ambient temperature \citep{souza2026ambient}.

The omitted winding heat scales with \(L^2\), while the imposed ambient offset stays constant. A correction fitted at one load can therefore have the wrong magnitude at another. The independent windows vary weather and load simultaneously. They test conditional transfer under their combined changes, leaving the separate causal contributions of weather and load unresolved.

\subsection{Implications for sensor and model selection}
A sensor that tracks a near-source maximum need not distinguish conduction from boundary transfer and ambient offset. Spatial separation can yield different sensitivity directions, which is why comparisons at equal sensor count are informative. The selected layouts do not cover all accessible physical sensor positions or establish an optimal design. Prior transformer sensor-placement research \citep{li2026sensors} and joint inverse heat-transfer studies \citep{shang2025joint} provide the broader context: sensor placement and inverse parameterisation should be considered together. Local singular values are useful diagnostics in this process, but their numerical values depend on parameter scaling, noise weighting and the operating trajectory.

The conservative estimator makes the physical inverse problem explicit without requiring a learned representation of the temperature field. This is useful here because only two or three constant coefficients are inferred and the forward system is inexpensive. The paired results assess whether the additional ambient parameter is supported by the selected observations and improves conditional transfer; they do not compare general-purpose solver families or establish an advantage for neural thermal modelling.

\subsection{Limits of the evidence}
The calibration and test temperatures are synthetic. The published Spanish field study provides a validation precedent, and its confidential measurements were unavailable for this campaign. The reference and inverse models share the same two-dimensional homogeneous diffusion structure, although their meshes and time steps differ. Both omit processes such as oil-flow redistribution, temperature-dependent properties, cooling-stage switching and asset-specific heat paths. The source-mismatch regime probes one prescribed departure from the model. Applying inferred coefficients to a physical transformer would require asset-specific validation.

Each scenario starts from a known uniform field. Real online monitoring would require an estimate of the initial state, whose uncertainty could interact with $k$, $h$ and $b$. The offset is spatially uniform, constant over time, and unchanged across both transfer periods. Thus, the experiment does not address time-varying local weather errors, shelter effects, direct solar loading, or wind-dependent convection. The ERA5-Land series provides a realistic environmental history but does not validate these omitted boundary processes.

Finally, the repeated-noise design measures sensitivity within a prescribed synthetic family. Five seeds are insufficient to establish a universal probability of improvement. Bounds and known heat capacity and source amplitudes materially constrain the inverse problem. Neither a low residual nor an apparently full-rank local Jacobian establishes calibrated uncertainty or global uniqueness. An operational digital twin would also require an identified asset, observation assimilation, and uncertainty tied to that asset \citep{kapteyn2021}; the present model is a controlled precursor to that validation stage.

\section{Conclusions}
We evaluated joint estimation of a constant ambient offset and effective heat-transfer coefficients from sparse synthetic temperatures. Historical ERA5-Land air temperatures near Aveiro drove the equivalent-medium model. The paired design assessed reconstruction at unobserved locations and conditional transfer under different weather and prescribed loads.

For nominal coefficients with nonzero imposed offsets, joint calibration reduces pooled field RMSE from $1.483$ to $0.434\Kel$, whereas at zero offset it increases the error from $0.234$ to $0.455\Kel$. With the same sensor count and low noise, spreading two sensors reduces mean joint-estimator error from $0.395$ to $0.179\Kel$. The source-amplitude challenge reveals a different failure: the joint estimator reports an approximately $3.98\Kel$ correction when the true offset is zero. Parameter flexibility, spatial observation diversity, and structural discrepancy must therefore be evaluated together.

A fitted ambient correction can represent a known input offset in a matched model or compensate for omitted physics in a misspecified model. The distinction matters when a parameter is interpreted physically or reused under changed conditions. Public grid and reanalysis records can supply contextual inputs for a field study. Access to measured temperatures and an independently tested asset model is needed before inferred coefficients or maximum temperatures can inform operational decisions.

\section*{Data and code availability}
The Sparse-Sensor Thermal Inference Benchmark archive and its frozen evaluation protocol are publicly available on \href{https://huggingface.co/datasets/ricardofitas/sparse-sensor-thermal-inference}{Hugging Face}. The archive includes 1,200 sparse-sensor calibration trials, 60 numerical reference-field windows on the common evaluation grid, the historical forcing and prescribed loads, and records for all 2,400 fits and 7,200 fit-by-scenario evaluations. The synthetic observations and reference fields are documented alongside the calibration and evaluation masks. Historical ambient forcing is derived from Copernicus Climate Change Service/ECMWF ERA5-Land hourly two-metre air temperature (DOI \href{https://doi.org/10.24381/cds.e2161bac}{10.24381/cds.e2161bac}), accessed through the Open-Meteo Historical Weather API \citep{cds2019era5land,OpenMeteoHistorical}.

The finite-volume solver, analysis code and wider exploratory record are maintained at \url{\RepoURL}; repository access is available on request. Section~\ref{sec:integration} documents the public grid sources and access conditions for the confidential Spanish field measurements.

\section*{Declaration of generative AI use}
A large language model (LLM) was used to assist with proofreading the manuscript, including language editing and checks for scientific consistency.

\renewcommand{\bibfont}{\small}
\setlength{\bibsep}{3pt}

\end{document}